\documentclass[conference]{IEEEtran}
\IEEEoverridecommandlockouts
\usepackage{cite}
\usepackage{amsmath,amssymb,amsfonts}
\usepackage{algorithmic}
\usepackage{algorithm}

\usepackage{graphicx}
\usepackage{textcomp}
\usepackage{xcolor}

\usepackage{hyperref}
\usepackage{booktabs}
\usepackage{longtable}
\usepackage{multirow}
\usepackage{makecell}

\def\BibTeX{{\rm B\kern-.05em{\sc i\kern-.025em b}\kern-.08em
    T\kern-.1667em\lower.7ex\hbox{E}\kern-.125emX}}
\begin{document}

\title{ITL-RSTDP: A Hardware-Efficient Reward-Modulated STDP Learning Engine with Intrinsic-Timing and Logarithmic Approximation}







\author{\IEEEauthorblockN{Haihang Xia, Xuecheng Wang, Xinyu Zhao, John Goodenough, Panagiotis A. Panagiotou, Charith Abhayaratne, \\ and Tiantai Deng}
\IEEEauthorblockA{\textit{School of Electrical and Electronic Engineering,}
\textit{University of Sheffield,
Sheffield, United kingdom} \\
hxia10@sheffield.ac.uk, t.deng@sheffield.ac.uk}
}

\maketitle
\begin{abstract}
Spiking neural networks (SNNs) have attracted increasing attention in applications such as communication systems and robotics due to their event-driven operation and low power consumption. Spike-timing-dependent plasticity (STDP) is widely adopted in SNNs for its event-driven and online learning capabilities. Reward-modulated STDP (R-STDP) extends conventional STDP by incorporating reward signals to enable task-oriented learning. 
However, large-scale SNNs require numerous R-STDP modules, imposing substantial hardware overhead.
To address this challenge, this paper proposes intrinsic-timing and logarithmic-approximation R-STDP (ITL-RSTDP), which exploits intrinsic spike timing and approximate arithmetic to reduce computational complexity and hardware costs.
Furthermore, a learning engine integrating leaky integrate-and-fire (LIF) neurons and ITL-RSTDP is developed and implemented on an FPGA. Compared with state-of-the-art designs, the proposed ITL-RSTDP FPGA implementation reduces LUT utilization by 9.48\%, improves throughput by 44.88\%, and decreases energy consumption per operation by 81.82\%.

\end{abstract}


\section{Introduction}
Spiking neural networks (SNNs) has attracted increasing attention due to its low-power characteristics and has been explored in a wide range of applications, including communications \cite{che23}, computer vision \cite{xiao25, fen22}, and industrial fault diagnosis \cite{xi25}. 

An SNN is generally characterized by its neuron model, learning algorithm, and network architecture \cite{liu24}. Common neuron models include Hodgkin--Huxley (HH) \cite{hod52}, Izhikevich \cite{izh04}, and leaky integrate-and-fire (LIF) \cite{xia25}. While the HH and Izhikevich models offer biologically realistic neuronal dynamics at the cost of computational complexity, the LIF model provides a simpler mathematical formulation with lower hardware resource requirements, making it particularly suitable for hardware-based SNN implementations \cite{car24}.
Spike-timing-dependent plasticity (STDP) is a biologically inspired Hebbian learning rule that has been widely adopted in neuromorphic systems due to its event-driven operation and local dependence on spike timing \cite{tav18}. By incorporating a reward signal into STDP, synaptic updates can be modulated according to task objectives, thereby enabling reinforcement learning and goal-directed learning \cite{flo07}.

A typical SNN may contain tens to hundreds of thousands of synapses, resulting in substantial computational overhead for local learning and synaptic weight updates \cite{wu21}. In addition, computations associated with STDP and neuron models are event-driven and exhibit highly asynchronous activity patterns, making specialized hardware architectures essential for achieving low power consumption and efficient resource utilization \cite{mic18}. Owing to their reconfigurability, high degree of parallelism, and capability for efficient event-driven processing, FPGAs provide a suitable platform for prototyping and deploying neuromorphic computing systems \cite{li23}.

Therefore, \cite{wan22} and \cite{he22} developed dedicated FPGA accelerators for R-STDP-based SNNs. 
However, their implementations remain computationally and resource intensive due to frequent spike-timing calculations and multiplication operations.
To address these limitations, this paper proposes intrinsic-timing and logarithmic-approximation reward-modulated STDP (ITL-RSTDP), which eliminates explicit spike-timing-difference calculations using intrinsic spike-history information and replaces conventional multiplications with logarithmic linear segmented multiplication (LLSMu), reducing hardware complexity and energy consumption, with potential for deployment on resource-constrained edge platforms. Furthermore, an ITL-RSTDP-based learning engine is developed and integrated into a fully connected prototype comprising a $4\times4$ LIF neuron array. The architecture employs direct weight-register access and crossbar-based connectivity to simplify the datapath. 
Both the ITL-RSTDP module and learning engine are implemented and evaluated on an FPGA.

\section{Intrinsic-Timing \& Logarithmic-Approximation Reward-Modulated STDP Learning Engine}
\subsection{Intrinsic-Timing \& Logarithmic-Approximation Reward-Modulated STDP (ITL-RSTDP)}
Mathematical formulation of STDP is given by \cite{zha25}
\begin{equation}
    \Delta w =
    \begin{cases}
    A_{+}\exp\left(-\Delta t / \tau_{+}\right), &  \Delta t \geq 0 \\
    - A_{-}\exp\left(\Delta t / \tau_{-}\right), &  \Delta t < 0.
    \end{cases}
    \label{eq:stdp}
\end{equation}

\begin{figure}[ht]
    \centering
    \includegraphics[width=0.85\linewidth]{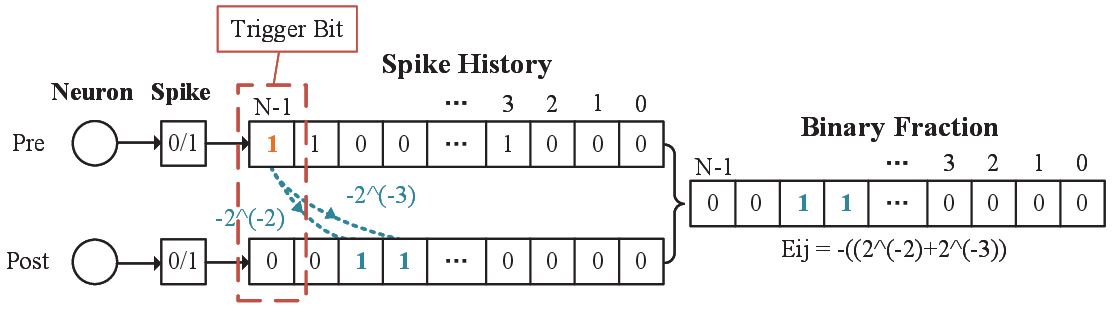}
    \caption{Spike-History-Based Intrinsic Timing Computation}
    \label{fig:itp_principle}
\end{figure}

In \eqref{eq:stdp}, $\Delta t = t_{post}-t_{pre}$ denotes the time difference between postsynaptic and presynaptic spikes, which determines the direction and magnitude of synaptic weight updates. The parameters $A_{+}$ and $A_{-}$ control the strengths of synaptic potentiation and depression, respectively, while $\tau$ denotes the time constant. Reward-modulated spike-timing-dependent plasticity (R-STDP) extends conventional STDP by incorporating a reward signal to modulate synaptic weight updates. Its mathematical formulation is given by \cite{fan23}
\begin{equation}
\begin{aligned}
E_{ij}[t] &= F_{\mathrm{STDP}}\bigl(x_i[t],y_j[t]\bigr), \\
Z_{ij}[t+1] &= \alpha_e Z_{ij}[t] + \beta_e E_{ij}[t], \\
\Delta w_{ij}[t] &= \eta r[t] Z_{ij}[t+1], \\
w_{ij}[t+1] &= w_{ij}[t] + \Delta w_{ij}[t],
\end{aligned}
\label{eq:rstdp}
\end{equation}
where $E_{ij}[t]$ represents the STDP update and $Z_{ij}[t]$ denotes the corresponding eligibility trace. The coefficients $\alpha_e$ and $\beta_e$ determine the trace decay and STDP contribution, respectively. The synaptic update is subsequently modulated by the reward signal $r[t]$ with learning rate $\eta$.
To simplify the hardware implementation of $E_{ij}[t]$, the exponential computation is approximated using a base-2 formulation with a compensation factor of $3/2$, as follows \cite{xia26}:
\begin{equation}
    \widetilde{E_{ij}[t]} =
    \begin{cases}
   \frac{3}{2} \cdot A_{+} \cdot 2^{-\Delta t}, &  \Delta t \geq 0 \\
    -  \frac{3}{2} \cdot A_{-} \cdot 2^{\Delta t}, & \Delta t < 0.
    \end{cases}
    \label{eq:2stdp}
\end{equation}
With the base-2 approximation, the spike-timing difference can be directly retrieved from the spike history, which stores intrinsic timing information, as illustrated in Fig. \ref{fig:itp_principle}. The corresponding power-of-two term can then be obtained through direct bit selection in a fixed-point representation, thereby eliminating the need for explicit exponential computation.

\vspace{-5pt}
To simplify the multiplication operations involved in computing eligibility trace and synaptic update, the proposed design employs LLSMu instead of conventional exact multiplication \cite{x25}.
For nonzero operands $x$ and $y$, the logarithmic approximation first determines $k_x=\lfloor\log_2 x\rfloor$, and $k_y=\lfloor\log_2 y\rfloor$, followed by $k=k_x+k_y$, and $s=x/2^{k_x}+y/2^{k_y}-2$. The compensated logarithmic approximation $\mathcal{M}(x,y)$ is then defined as
\begin{equation}
\mathcal{M}(x,y)=
\begin{cases}
0, & xy=0,\\
2^k(1+s+c), & s<1,\\
2^{k+1}(s+c/2), & s\geq 1,
\end{cases}
\label{eq:llsmu_approx}
\end{equation}
where $c=0.08333$ is the compensation constant. Subsequently, an operand segmentation scheme is introduced to improve computational efficiency and further reduce approximation error. The computation is expressed as follows:
\begin{equation}
\begin{aligned}
\widetilde{P} ={}
m_1 2^{2N} 
+ (m_2-m_1-m_0)2^N+m_0,
\end{aligned}
\label{eq:llsmu}
\end{equation}
\begin{equation}
\begin{aligned}
&m_0 = \mathcal{M}(A_L,B_L),
m_1 = \mathcal{M}(A_H,B_H),\\
&m_2 = \mathcal{M}(A_H+A_L,B_H+B_L).
\end{aligned}
\label{eq:llsmu_partial}
\end{equation}







\subsection{LIF Neuron Model}
The proposed ITL-RSTDP learning engine employs the LIF model for neuronal computation. The discretized LIF neuron model, with its multiplication operations approximated using the proposed LLSMu to reduce hardware resource utilization, is expressed as \cite{x25}
\begin{equation}
    \label{eq.LIF}
    V[t+1] =  \operatorname{LLSMu} \left(e^{-\frac{1}{\tau}},(V[t]-E_{rest})\right) + E_{rest} + I.
\end{equation}

\subsection{ITL-RSTDP Learning Engine}
\begin{figure}[ht]
    \centering
    \includegraphics[width=0.85\linewidth]{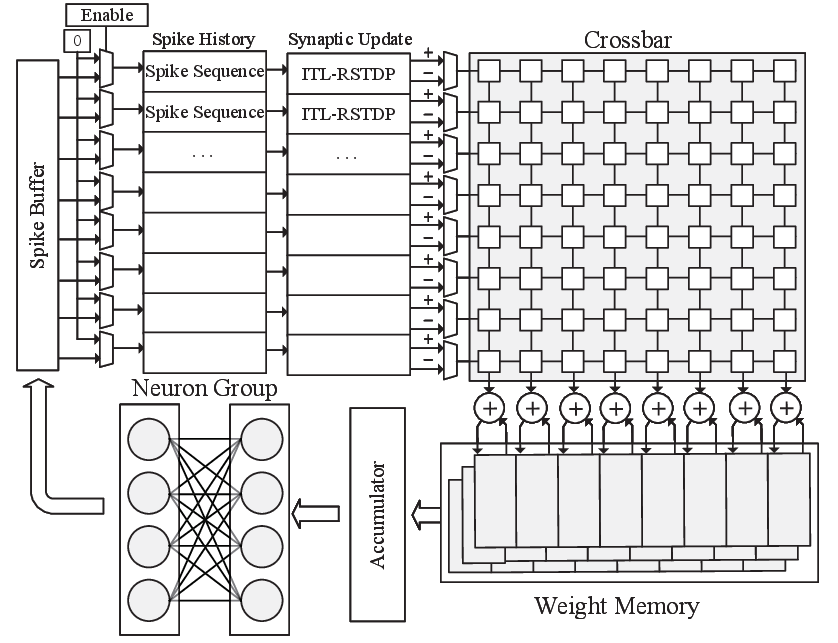}
    \caption{Structure of ITL-RSTDP Learning Engine}
    \label{fig:engine}
\end{figure}

A prototype ITL-RSTDP learning engine integrating the proposed learning rule with approximate-computing LIF neurons was developed, as illustrated in Fig. \ref{fig:engine}. The engine comprises eight fully connected LIF neurons. Generated spikes are stored in a spike buffer and recorded in the corresponding spike-history registers, which provide timing information for eligibility trace computation. The ITL-RSTDP module subsequently computes the synaptic weight updates, which are routed through a crossbar for accumulation and storage in the weight memory. During neuronal processing, the corresponding synaptic weights are retrieved from memory and accumulated according to the neuronal connectivity to generate synaptic inputs. This memory-based connectivity scheme simplifies data routing and provides a scalable and reusable architecture for constructing larger SNN systems.

\vspace{-5pt}

\section{Software Implementation}
A Python-based emulator of ITL-RSTDP was developed to evaluate the impact of approximation-induced errors on learning behavior at both the synaptic and network levels.
\subsection{Synaptic Drift and Weight Dynamics Analysis}
\begin{figure}[ht]
    \begin{minipage}[t]{0.49\linewidth}
        \centering
        \includegraphics[width=1\textwidth]{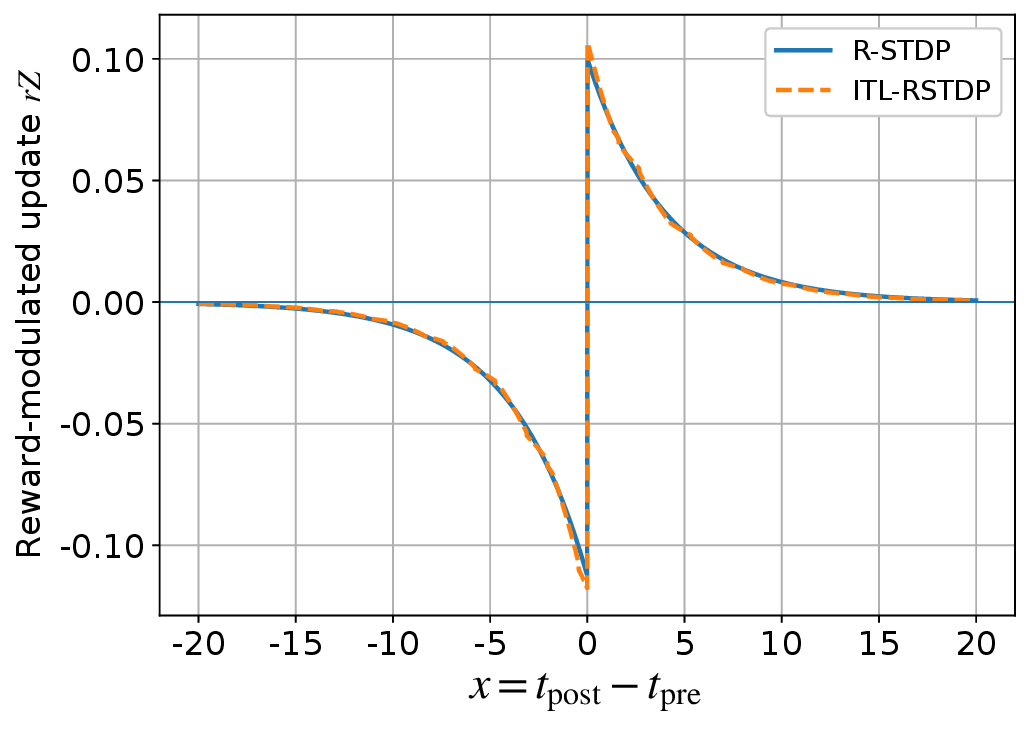}
        
        \scriptsize{(a) STDP learning curve.}
    \end{minipage}
    \begin{minipage}[t]{0.49\linewidth}
        \centering
        \includegraphics[width=1\textwidth]{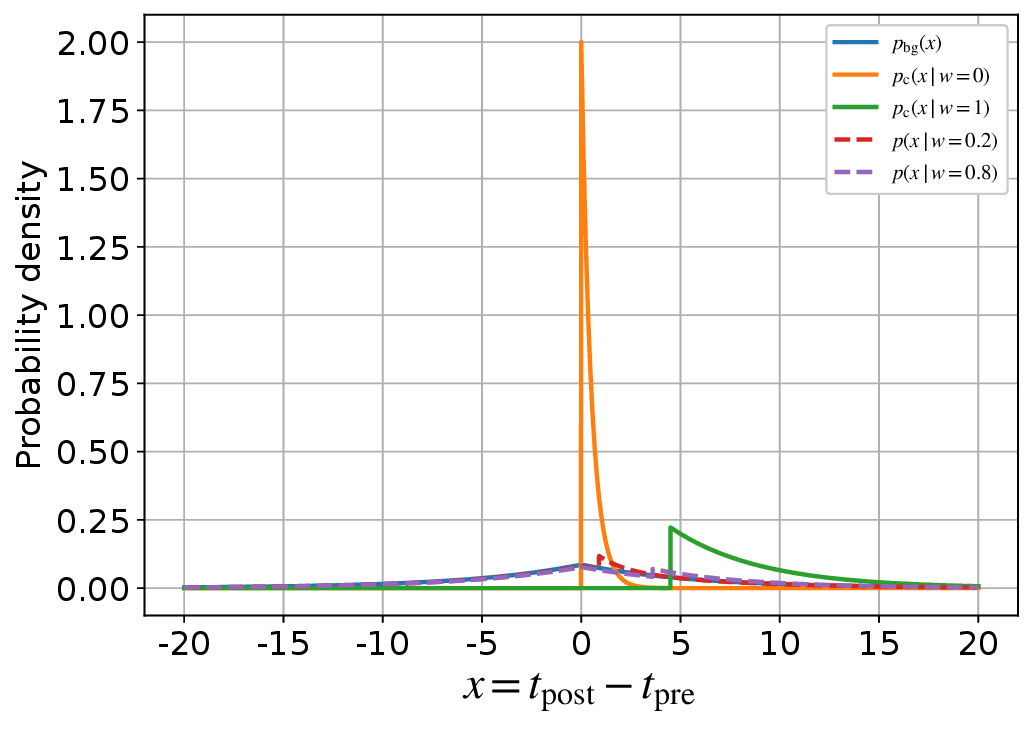}  
        
        \scriptsize{(b) Spike-Timing Distribution.}
        \end{minipage}

        \begin{minipage}[t]{0.49\linewidth}
        \centering
        \includegraphics[width=1\textwidth]{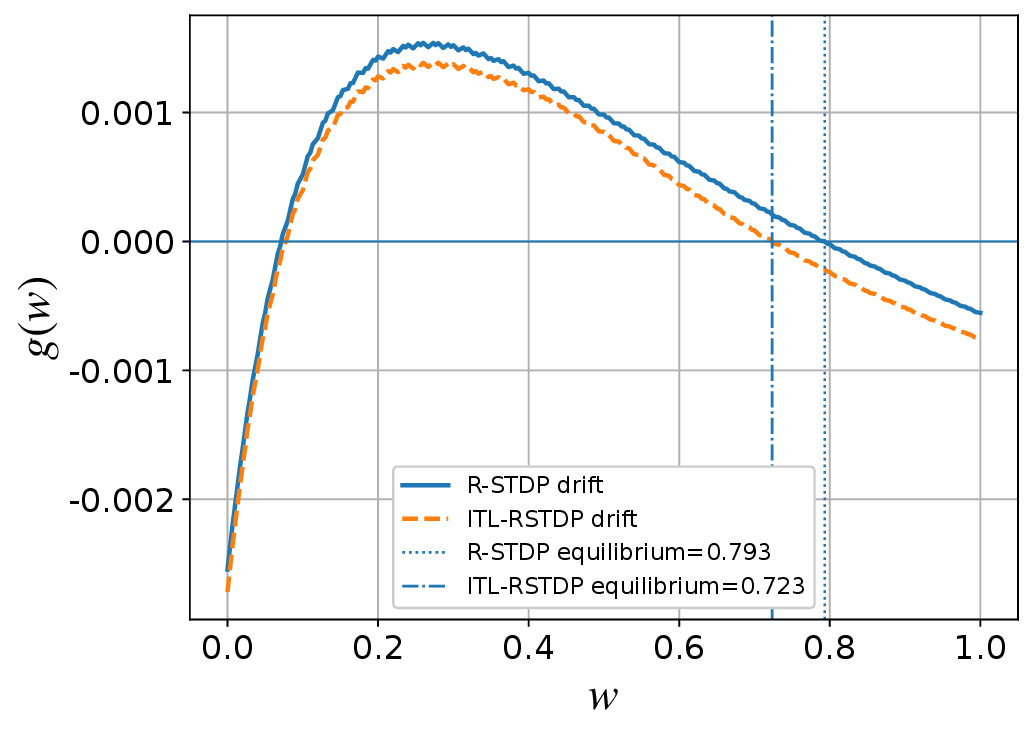}
        
        \scriptsize{(c) Mean Drift Under The Timing Model.}
    \end{minipage}
    \begin{minipage}[t]{0.49\linewidth}
        \centering
        \includegraphics[width=1\textwidth]{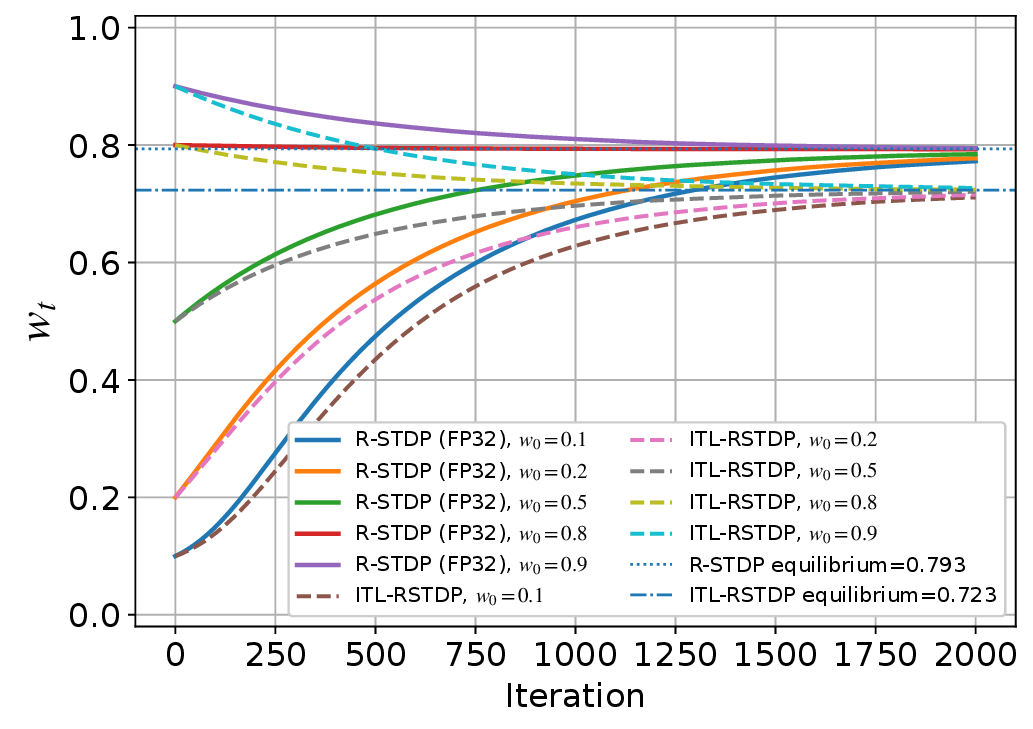}  
        
        \scriptsize{(d) Weight Evolution Comparison.}
    \end{minipage}
    \caption{Comparison of Learning Dynamics.}
    \label{fig:stdp_window}
\end{figure}

Fig. \ref{fig:stdp_window}(a) compares the learning curves of ITL-RSTDP and the 32-bit floating-point R-STDP baseline. The curves exhibit close agreement, with an NRMSD of only 0.658\%, indicating that ITL-RSTDP introduces minimal approximation error. To evaluate the weight-evolution dynamics of STDP, a mean-field synaptic drift model is adopted \cite{bur04}. The normalized synaptic weight is updated as
\begin{equation}
    w_{t+1} = \Pi_{[0,1]}
    \left(w_t + \eta g(w_t)\right),
    \quad
    g(w) = \int F(x)p(x\mid w)\,dx,
    \label{eq:weight_drift}
\end{equation}
where $\Pi_{[0,1]}$ constrains the weight to $[0,1]$, $\eta$ is the learning rate, and $F(x)$ denotes the STDP weight-update function. The spike-timing distribution $p(x\mid w)$ is modeled as a mixture of background and causal events:
\begin{equation}
\begin{aligned}
p(x\mid w) ={}&
\bigl[1-\rho(w)\bigr]
\frac{e^{-|x|/b}}{2b} \\
&+ \rho(w)
\frac{e^{-[x-\mu(w)]/a(w)}}{a(w)}
\mathbb{I}[x\geq\mu(w)],
\end{aligned}
\label{eq:timing_distribution}
\end{equation}
where $\mathbb{I}[\cdot]$ is the indicator function. The weight-dependent parameters are defined as
\begin{equation}
\begin{aligned}
\rho(w) = \frac{\alpha w}{1+\beta w},
\mu(w) = m_0+m_1w,
a(w) = a_0+a_1w,
\end{aligned}
\label{eq:drift_parameters}
\end{equation}
where $\rho(w)$ controls the contribution of causal spike pairs, while $\mu(w)$ and $a(w)$ determine their timing offset and dispersion, respectively. A synaptic drift model was further established using parameters extracted from an STDP-based SNN trained on the MNIST dataset. As shown in Fig. \ref{fig:stdp_window}, the equilibrium weights of ITL-RSTDP and the conventional R-STDP with exact computation differ by only 8.83\%, indicating that the approximation-induced errors have a limited impact on synaptic weight evolution and convergence behavior. Since most spike-timing differences are within 15 time steps, as shown in Fig. \ref{fig:stdp_window}(b), ITL-RSTDP employs a 15-step temporal window and a 16-bit fixed-point format (1, 4, 11) for hardware implementation.


\vspace{-5pt}

\subsection{Network Level Analysis}

To evaluate the impact of approximation-induced errors on SNN performance, ITL-RSTDP was evaluated using three SNN architectures across four datasets: a two-layer fully connected SNN for MNIST, a six-layer deep convolutional SNN (DCSNN) for Fashion-MNIST, and a five-layer convolutional SNN (CSNN) for DVS128 Gesture and laboratory-collected motor fault diagnosis data \cite{xi26}.
As shown in Table~\ref{tab:nn_comp}, ITL-RSTDP maintains classification accuracy comparable to conventional R-STDP across different network scales and datasets, demonstrating the negligible impact of approximation-induced errors and its potential for practical SNN applications.
\begin{table}
    \centering
    \caption{Evaluation results for different STDP methods across network architectures and datasets}
    \resizebox{0.5\textwidth}{!}{
    \renewcommand{\arraystretch}{1.2} 
    \setlength{\tabcolsep}{5pt}     
    \begin{tabular}{cccc}
        \toprule
        \toprule
        \multirow{2}{*}{\makecell{\\Network}}& \multirow{2}{*}{\makecell{\\Dataset}} &  \multicolumn{2}{c}{RSTDP} \\
        \cline{3-4}
         &   & Original  & ITL-RSTDP\\
        \hline
        2-layer SNN  & MNIST & $98.56\% \pm 0.05\%$ & $98.55\% \pm 0.09\%$ \\
        6-layer DCSNN  & F-MNIST & $90.67\% \pm 0.08\%$ & $ 91.15\% \pm 0.06\%$ \\
        6-layer DCSNN  & DVS128 & $77.89 \% \pm  1.57\%$ & $79.05\% \pm 1.75\% $ \\
        5-layer CSNN & Rotor Fault & $99.20\% \pm 0.13\%$ & $ 99.25\% \pm 0.04\%$ \\
        \bottomrule
        \bottomrule
    \end{tabular}}
    \label{tab:nn_comp}
    
    \raggedright 
    \vspace{-10pt}
\end{table}









\begin{table*}[ht]
    \centering
    \caption{Overall Comparison of FPGA Implementations of the ITP-STDP Learning Algorithm and Prior Designs}
    \resizebox{\textwidth}{!}{
    \begin{tabular}{cccccccc}
    \toprule \toprule
    \textbf{Model} &
    \textbf{P-STDP}\cite{man20} &
    \textbf{T-STDP}\cite{lam19} &
    \textbf{P-STDP}\cite{lam19} &
    \textbf{R-STDP}\cite{yan23} &
    \textbf{LUT-based R-STDP} &
    \textbf{ITL-RSTDP} &
    \textbf{Learning Engine} \\
    \midrule

    FPGA Platform
    & Zynq-7000
    & Spartan-6
    & Spartan-6
    & Zynq UltraScale+
    & Zynq UltraScale+
    & Zynq UltraScale+
    & Zynq UltraScale+ \\

    Bitwidth
    & 20-bit fixed-point
    & 18-bit fixed-point
    & 18-bit fixed-point
    & 16-bit fixed-point
    & 16-bit fixed-point
    & 16-bit fixed-point
    & 16-bit fixed-point \\

    Slice Registers
    & 122
    & 1370
    & 642
    & 460
    & 1231
    & 780 
    & 10110\\

    Slice LUTs
    & 911
    & 1943
    & 859
    & 1435
    & 3663
    & 1299
    & 15218\\

    DSP Block
    & 16
    & NR
    & NR
    & 0
    & 0
    & 0
    & 0 \\

    Maximum Operating Frequency
    & NR
    & 362 MHz
    & 362 MHz
    & 250 MHz
    & 103.75 MHz
    & 362.19 MHz 
    & 192.94 MHz\\

    Throughput
    & NR
    & 814.5 MB/s
    & 814.5 MB/s
    & 500 MB/s
    & 207.5 MB/s
    & 724.38 MB/s 
    & 385.88 MB/s\\

    Latency
    & NR
    & NR
    & NR
    & NR
    & 149.09 ns
    & 41.42 ns 
    & 119.21\\

    Power
    & NR
    & 222 mW
    & 128 mW
    & 205 mW
    & 9 mW
    & 27 mW 
    & 319 mW\\

    Energy Consumption
    & NR
    & 613.26 pJ/SOP
    & 353.59 pJ/SOP
    & 820 pJ/SOP
    & 86.8 pJ/SOP
    & 149.1 pJ/SOP 
    & 3182.4 pJ/SOP\\

    Energy Efficiency
    & NR
    & 1.63 GOPS/W
    & 2.83 GOPS/W
    & 1.22 GOPS/W
    & 11.52 GOPS/W
    & 6.71 GOPS/W 
    & 0.314 GOPS/W\\

    \bottomrule
    \bottomrule
    \\[-2ex]
    \end{tabular}}
    \label{tab:stdp_comp}
    \raggedright \scriptsize{NR means not reported; SOP means Spike Operations; R-STDP means Reward-Modulated STDP; P-STDP means pair-based STDP;
    }
    \vspace{-10pt}
\end{table*}

\section{Hardware Implementation \& Result}
The proposed ITL-RSTDP and its learning engine prototype were designed in Verilog HDL and implemented on the Xilinx Zynq UltraScale+ ZCU102 FPGA using Vivado 2023.2.
\subsection{FPGA Implementation}
\begin{figure}[ht]
    \centering
    \includegraphics[width=0.8\linewidth]{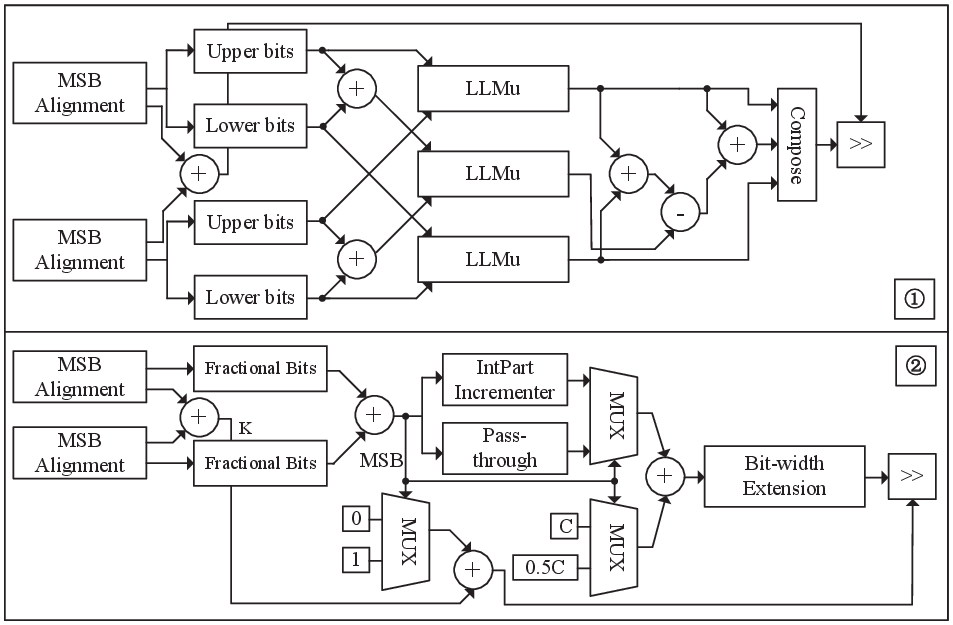}
    \caption{Hardware Structure of LLSMu}
    \label{fig:hardware_llsmu}
\end{figure}

Fig. \ref{fig:hardware_llsmu}(1) presents the LLSMu architecture, where each input operand is divided into high- and low-order halves. The low-order halves, high-order halves, and sums of the respective halves are then processed by LLMu units to compute the three partial products, $m_0$, $m_1$, and $m_2$, respectively, as defined in \eqref{eq:llsmu_partial}. The LLMu architecture is illustrated in Fig. \ref{fig:hardware_llsmu}(2), with its dataflow following the computation defined in \eqref{eq:llsmu_approx}. Once the three partial products are obtained, the remaining LLSMu operations are performed according to \eqref{eq:llsmu} to reconstruct the final approximate product.

\begin{figure}[ht]
    \centering
    \includegraphics[width=0.85\linewidth]{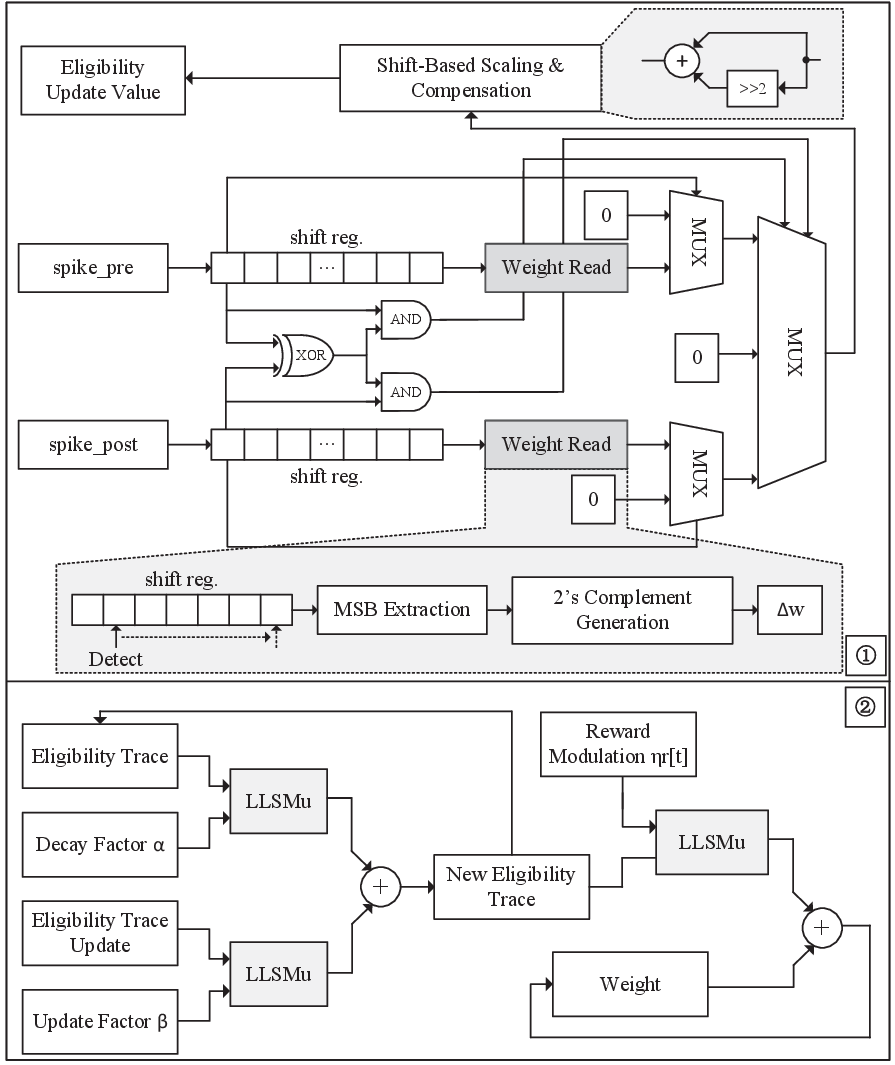}
    \caption{Hardware Structure of ITL-RSTDP}
    \label{fig:hardware_itl}
\end{figure}

The ITP-STDP hardware architecture is illustrated in Fig. \ref{fig:hardware_itl}(1). Presynaptic and postsynaptic spikes are stored in two separate shift registers, and the corresponding weight-update values are retrieved according to their relative firing order. The weight readout module directly extracts MSB values from the shift registers, with two's-complement conversion applied to determine their signs, thereby enabling pair-STDP computation. Finally, the resulting values are compensated by a factor of $3/2$ using simple shift-and-add operations to obtain $E_{ij}$. The pairs of $E_{ij}$ and $\beta_e$, and $\alpha_e$ and $Z_{ij}[t]$, are fed into two LLSMu units to compute their respective products. The resulting products are summed and subsequently multiplied by $\eta r[t]$ using a third LLSMu unit to obtain the synaptic weight update. Finally, the update is accumulated with the previous synaptic weight to produce the new weight.

\vspace{-5pt}

The hardware architecture of the proposed ITL-RSTDP learning engine is illustrated in Fig. \ref{fig:engine}. The engine comprises eight fully connected LIF neurons, each implemented with an eight-stage pipeline based on \eqref{eq.LIF}. The generated spikes are sequentially stored in spike-history registers, from which $E_{ij}$ is obtained and supplied to the ITL-RSTDP module for synaptic weight update computation. The resulting weight updates are then processed through a crossbar-selected accumulator and fed back to the neuron datapath.

\subsection{FPGA Implementation Result}
Table~\ref{tab:stdp_comp} compares the FPGA implementation results of ITL-RSTDP with state-of-the-art designs. A baseline R-STDP implementation using LUT-based exponential computation was also developed for comparison. Compared with this baseline, ITL-RSTDP reduces slice register and LUT utilization by 36.59\% and 64.54\%, respectively, while increasing throughput by $2.49\times$ and reducing latency by 72.22\%. Its higher power consumption may result from the lower switching activity of the baseline's LUT-based computation. Compared with the 16-bit R-STDP implementation in \cite{yan23}, ITL-RSTDP requires more slice registers but reduces LUT utilization by 9.48\%. Furthermore, ITL-RSTDP achieves a 44.88\% increase in throughput and a $5.5\times$ improvement in energy efficiency. Despite implementing a more complex learning rule than the STDP variants in \cite{man20,lam19}, ITL-RSTDP achieves lower LUT utilization than all except P-STDP, while delivering the highest operating frequency and lowest energy consumption per operation. Specifically, its energy consumption per operation is reduced by 57.83\%--75.69\% compared with \cite{lam19}. 
These results demonstrate the hardware efficiency of ITL-RSTDP in terms of resource utilization, throughput, and energy efficiency.

The FPGA implementation results of the ITL-RSTDP learning engine are also presented in Table~\ref{tab:stdp_comp}. The prototype, comprising 8 LIF neurons and 16 synapses, utilizes only 1.84\% of the available slice registers and 5.55\% of the LUTs, while achieving a throughput of 385.88 MB/s at a power consumption of 319 mW. These results demonstrate its resource and energy efficiency, highlighting its potential for scaling to larger FPGA-based SNNs.

\section{conclusion}

This paper presents a novel hardware-efficient R-STDP design, termed ITL-RSTDP,, and its integration into an LIF-based learning engine. Comprehensive evaluations were conducted at both synaptic and network levels, followed by FPGA implementation and hardware performance evaluation. Experimental results demonstrate that ITL-RSTDP introduces minimal approximation errors without compromising classification accuracy. Compared with state-of-the-art R-STDP implementations, the proposed design reduces LUT usage by 9.48\%, increases the maximum operating frequency by 45.28\%, and achieves a $4.5\times$ improvement in energy efficiency.

\end{document}